\documentclass[
  aps,
  prb,
  reprint,
  superscriptaddress,
  amsmath,
  amssymb,
  floatfix
]{revtex4-2}

\usepackage{graphicx}
\usepackage[T1]{fontenc}
\usepackage{url}
\newcommand{\vph}{v_{\mathrm{ph}}}
\newcommand{\vsaw}{v_{\mathrm{SAW}}}

\usepackage[colorlinks=true,
            linkcolor=blue,
            citecolor=blue,
            urlcolor=blue]{hyperref}

\begin{document}
\title{Generation of finite-wave-vector spin waves by magnetoacoustic spin-Cherenkov excitation}

\author{Kawa Noman}
\email{weiler@rptu.de}
\affiliation{Department of Physics and Landesforschungszentrum OPTIMAS,
RPTU Kaiserslautern-Landau, 67663 Kaiserslautern, Germany}

\author{Matthias R. Schweizer}
\affiliation{Department of Physics and Landesforschungszentrum OPTIMAS,
RPTU Kaiserslautern-Landau, 67663 Kaiserslautern, Germany}

\author{Vitaliy I. Vasyuchka}
\affiliation{Department of Physics and Landesforschungszentrum OPTIMAS,
RPTU Kaiserslautern-Landau, 67663 Kaiserslautern, Germany}

\author{Mathias Weiler}
\email{weiler@physik.uni-kl.de}
\affiliation{Department of Physics and Landesforschungszentrum OPTIMAS,
RPTU Kaiserslautern-Landau, 67663 Kaiserslautern, Germany}

\date{\today}
\begin{abstract}
Conventional microwave antennas select the wave vector of excited spin waves primarily
through their geometry, limiting tunability. In the spin-Cherenkov effect, the wave vector
is instead selected by matching the velocity of a moving source to the spin-wave phase velocity.
This effect was recently demonstrated using optically induced picosecond strain pulses propagating
through the thickness of a dielectric ferrimagnet, but the influence of their spatiotemporal
confinement on spin-wave dynamics remains largely unexplored. Here, we use micromagnetic
simulations of a 10-nm-thick CoFeB film driven by localized traveling strain pulses synthesized
from ten surface acoustic wave (SAW) harmonics. Tuning the external magnetic field shifts
the spin-wave dispersion relative to the fixed acoustic spectrum: at $5~\mathrm{mT}$, the
spin-wave branch lies between harmonics; at $9.5~\mathrm{mT}$, it approaches the tenth harmonic;
and at $13~\mathrm{mT}$, it lies above the highest harmonic. The Fourier-synthesized source excites
finite-wave-vector spin waves when its velocity matches the spin-wave phase velocity; at $9.5~\mathrm{mT}$,
this results in a direct resonant excitation by the tenth harmonic of the magnetoelastic excitation.
Multiharmonic excitation produces a
magnetization wake trailing the localized strain pulse, whereas continuous driving at the tenth SAW
harmonic alone, with the same total acoustic energy, produces a conventional periodic magnetoelastic response.
At large drive amplitudes, harmonics absent from the drive emerge in the
magnetization response with superquadratic power scaling, signaling nonlinear
spin dynamics. We discuss detection by Brillouin light scattering and spin
pumping, and experimentally demonstrate multiharmonic SAW generation using
broadband interdigital transducers (IDTs).
\end{abstract}

\maketitle

\section{Introduction}

Spin waves are collective magnetic excitations that can transmit and
process information without relying on charge
transport~\cite{Chumak2015,Pirro2021,Flebus2024}. Magnons are the quanta of
spin waves and their wavelengths, frequencies, propagation directions,
and nonlinear interactions can be controlled through magnetic fields,
device geometry, and local spin torques, making them promising carriers
for reconfigurable magnonic circuits and
wave-based computing~\cite{Kruglyak2010,Krawczyk2014,Chumak2022,Pirro2021,Chumak2015}.
Realizing these applications requires efficient sources of propagating
magnons with controllable wave vectors~\cite{Gruszecki2016,Vogt2014}.
In particular, selecting a desired wave vector at the point of excitation
offers a way to control which modes are launched and how they propagate
through a magnetic medium.

In spin-wave devices, the spin-wave wavelength is often defined by the
geometry of the excitation microwave antenna. A complementary route to
wave-vector-selective excitation exploits the motion of a localized
source: its velocity selects the emitted modes through phase matching
with the wave dispersion~\cite{Hu2017,Filatov2026}. The wave-vector
selection is then not caused by the spatial dimensions of a stationary
antenna but by the dynamics of the excitation itself. This approach
exploits the Cherenkov effect, in which a source moving through a medium
can radiate waves when its speed exceeds the minimum relevant phase
velocity; the emitted modes satisfy a phase-matching condition between
the source motion and the wave dispersion~\cite{FrankTamm1937}. The
magnetic analogue, commonly referred to as the spin-Cherenkov effect,
has been discussed for moving magnetic perturbations~\cite{Yan2013}.
Related Cherenkov-like spin-wave emission was predicted for rapidly
moving domain walls in magnetic nanotubes when the domain-wall velocity
approaches the spin-wave phase velocity~\cite{yan_fast_2011}.
Micromagnetic simulations subsequently showed that a moving localized
magnetic-field perturbation can generate propagating spin-wave fronts
whose wave vectors are determined by the source velocity and magnetic
dispersion~\cite{Yan2013}. These studies establish the motion of a
localized magnetic perturbation as a means of selecting spin-wave modes.

Here, we extend this concept to a coherent magnetoacoustic excitation
scheme in which propagating surface acoustic wave (SAW) strain pulses
act as the moving source. Through magnetoelastic coupling, strain
produces a dynamic effective magnetic field in a
ferromagnet~\cite{Weiler2011,Dreher2012,Vanderveken2021,Kamra2015}.
SAWs therefore translate a traveling mechanical disturbance into a moving
magnetic excitation, and they can be generated
electrically~\cite{white_direct_1965,Gowtham2015}. Interdigital transducers
(IDTs) launch SAWs on piezoelectric
substrates~\cite{white_direct_1965,Dreher2012},
and Fourier synthesis of their harmonics~\cite{Schulein2015,Weiss2018}
enables the generation of radiofrequency nanomechanical pulses of controllable shapes.
This harmonic control makes it possible to tune both the temporal
waveform and the spatial localization of the traveling strain.
Combining this control of the source profile with a well-defined
acoustic velocity provides a route to select finite-wave-vector
spin-wave modes through dynamical phase matching, rather than solely
through the static geometry of a microwave
antenna~\cite{Gowtham2015,Chumak2015,Geilen2022,Filatov2026}.
 
Recent experiments demonstrated the magnon-Cherenkov effect for an optically
induced picosecond strain pulse traversing the thickness of a dielectric
ferrimagnet~\cite{Filatov2026}: a femtosecond-laser-heated Au transducer
launched the strain pulse, which acted as a localized, fast-moving
magnetoelastic perturbation emitting exchange spin waves, and a delayed probe
pulse detected the resulting magnetization dynamics via polarization rotation.
In that geometry, the strain propagates normal to the film at a velocity of
several $\mathrm{km\,s^{-1}}$ and excites phase-matches short-wavelength exchange
modes, whereas SAWs propagate in the film plane and can instead phase-match
longer-wavelength, dipole-dominated spin waves. However, how the
spatiotemporal localization of the driving strain controls spin-Cherenkov
excitation for laterally propagating, dipole-dominated spin waves, as
accessible with SAWs, has not yet been systematically investigated.

We address this gap using micromagnetic simulations of a 10-nm-thick
cobalt-iron-boron (CoFeB) film driven by a prescribed, laterally
propagating strain profile. We show that spatial localization of the magnetoelastic
excitation distinguishes the spin-Cherenkov response from conventional continuous-wave
excitation. While a continuous single-harmonic drive produces a periodic magnetoelastic
response, a localized multiharmonic strain pulse excites finite-wave-vector spin waves through velocity-based phase matching, leaving a magnetization wake behind the moving source.
Following the Fourier-synthesis approach of Refs.~\cite{Schulein2015,Weiss2018}, ten simultaneously excited harmonics of an IDT-driven SAW with a fundamental frequency of 354~MHz form periodic, localized traveling strain pulses. We compare the magnetic response to this drive with that produced by continuous excitation at the tenth harmonic alone,
with both strain waveforms normalized to the same total acoustic energy. We
analyze both responses in reciprocal and real space to examine spectral
selection and wake formation, and we characterize the spatial decay and group
velocity of the wake. We further examine how the response depends on the drive
amplitude, including the onset of nonlinear harmonic generation
(Sec.~\ref{sec:nonlinear}). The dependence on harmonic composition of the strain pulse, magnetic field
orientation, and film thickness is given in the Supplemental Material.

\subsection{Phase-velocity matching and wave-vector selection}
\label{sec:phase-matching}
\begin{figure}[tb]
\centering
\includegraphics{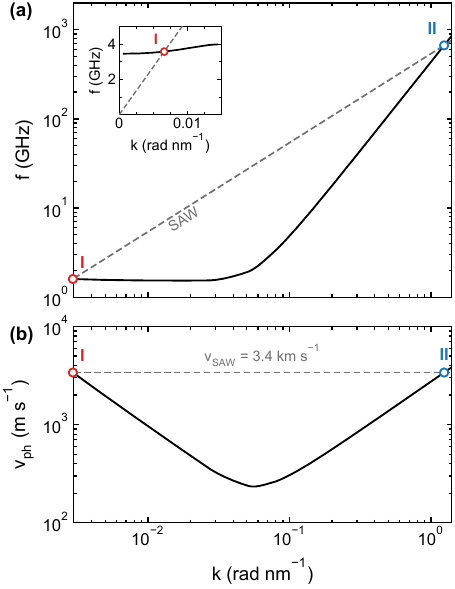}
\caption{Ideal phase-matching configuration for spin-Cherenkov excitation.
(a) Calculated dipole-exchange spin-wave dispersion $f(k)$ for a
10-nm-thick CoFeB film in the backward-volume spin-wave geometry at
$\mu_0H_0=10~\mathrm{mT}$, together with the gray dashed SAW dispersion
for $\vsaw=3.4~\mathrm{km\,s^{-1}}$. Open circles mark the two
phase-matching solutions: $\mathrm{I}$ is predominantly dipolar and
has the longer wavelength, whereas $\mathrm{II}$ is exchange dominated
and has the shorter wavelength. The inset magnifies the vicinity of
solution $\mathrm{I}$. (b) Corresponding spin-wave phase velocity on a
logarithmic wave-vector scale. Intersections with the dashed horizontal
line at $\vsaw$ identify the same two solutions.}
\label{fig1_motivation}
\end{figure}

The central idea of spin-Cherenkov excitation is that a moving source
selects spin-wave modes by their phase velocity, so that the wave vector is
not fixed solely by the source geometry. Yan et al.~\cite{Yan2013}
described this as a resonance effect and demonstrated it numerically
for a moving localized magnetic-field pulse. Consider a pulse of fixed
shape $h(x-vt)$ moving at constant speed $v$ along a thin-film strip,
treated as a one-dimensional waveguide. Introducing the co-moving
coordinate $\xi=x-vt$ rewrites the spin-wave phase $kx-\omega t$ as
$k\xi+(kv-\omega)t$. In the ideal limit of an infinitely long
interaction, resonant excitation requires this phase to remain
stationary relative to the moving source, giving $\omega=kv$.
This velocity match is the kinematic resonance condition for
spin-Cherenkov excitation~\cite{Yan2013}. This condition also
determines what the source must provide. A source with a
single wave vector, such as a continuous harmonic wave, can only drive modes at
that wave vector, and whether it does so is then a question of conventional
magnetoelastic resonance ~\cite{Kunz2026} . A source localized to a width $w$ instead has a
wave-vector spectrum of width $k\lesssim2\pi/w$, so the phase-matched mode, which
satisfies $\omega(k)=kv$, lies inside the spectrum without having been chosen
in advance, and the dispersion rather than the source geometry decides which
mode is launched. Localization of the source to the scale of the spin-wave wavelength is
therefore a crucial requirement of spin-Cherenkov excitation, not merely a
detail of the drive.

We assume a linear acoustic dispersion,
$\omega_{\mathrm{SAW}}(k)=k\vsaw$, so that $\vsaw$ is independent of
$k$ and the phase and group velocities of the SAW are identical.
The candidate resonant modes are then the intersections of the
spin-wave dispersion $\omega(k)$ with this acoustic dispersion.
For $\vsaw>0$ and positive-frequency modes with $k>0$, these
intersections satisfy $\vph(k)=\omega(k)/k=\vsaw$. Their actual
excitation strengths also depend on the source spectrum.
Accordingly, spin-wave resonance and spin-Cherenkov
emission are complementary descriptions of the same matching condition.
The Cherenkov picture implicitly assumes a source spectrum in reciprocal
space broad enough to contain the phase-matched mode; phase matching,
$\omega(k)/k = v_\mathrm{SAW}$, is then equivalent to matching both the
frequency and the wave number, since every component of the moving source satisfies $\omega(k)=k\vsaw$.
For a source with a discrete spectrum, the resonance picture is more natural:
in the linear regime, only modes at frequencies and wave numbers present in
the source spectrum are excited, with a strength set by the spectral weight at those points.

Figure~\ref{fig1_motivation} illustrates this relation for a
10-nm-thick CoFeB film in the backward-volume spin-wave geometry at
$\mu_0H_0=10~\mathrm{mT}$ and $\vsaw=3.4~\mathrm{km\,s^{-1}}$
(a representative value for a Rayleigh SAW on Y-cut, Z-propagating
LiNbO$_3$ with an electrically shorted
surface~\cite{Datta1986,Kawada2025}).
In panel~(a), the spin-wave dispersion intersects the acoustic
dispersion twice. Solution $\mathrm{I}$ occurs
at a smaller wave vector and has a longer wavelength and predominantly
dipolar character, whereas solution $\mathrm{II}$ occurs at a larger
wave vector, has a shorter wavelength, and is exchange dominated.
The inset shows a close-up of the crossing at solution $\mathrm{I}$.
Panel~(b) presents the same criterion in terms of the spin-wave phase
velocity: both solutions occur where $\vph(k)=\vsaw$. For the
dispersion shown, the source speed exceeds the minimum spin-wave
phase velocity, giving two kinematically allowed wave vectors and
hence two candidate wavelengths~\cite{Yan2013} for magnetoacoustic spin-Cherenkov radiation.

\section{Micromagnetic model}

\subsection{Magnetization dynamics and magnetoelastic coupling}

\begin{figure}[tb]
\centering
\includegraphics{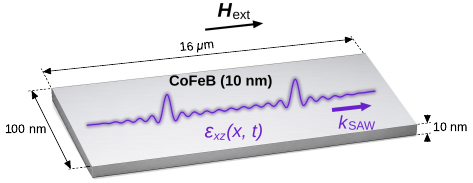}
\caption{Micromagnetic simulation geometry. A periodically repeated
$16~\mu\mathrm{m}\times100~\mathrm{nm}\times10~\mathrm{nm}$ unit cell
with in-plane periodic boundary conditions represents an extended
CoFeB film. The external field and nominal SAW wave vector are
parallel to $x$, defining the backward-volume spin-wave geometry. The
prescribed shear strain $\epsilon_{xz}$ propagates along $+x$
within a stationary spatial window.}
\label{fig:setup}
\end{figure}

To investigate how a localized traveling strain source excites spin
waves, we solve the magnetization dynamics of a CoFeB film driven
by magnetoelastic interaction with a prescribed dynamic strain profile.
Figure~\ref{fig:setup} shows the simulation geometry: a periodically
repeated $16~\mu\mathrm{m}\times100~\mathrm{nm}\times10~\mathrm{nm}$
unit cell with in-plane periodic boundary conditions represents an
extended CoFeB film. The external magnetic field $\mathbf{H}_0$ and the
nominal SAW propagation direction are parallel to $+x$, defining
the backward-volume spin-wave geometry in which the equilibrium magnetization
and spin-wave propagation are aligned.
The mesh contains $4096\times32\times4$ cells of approximately
$3.91~\mathrm{nm}\times3.13~\mathrm{nm}\times2.50~\mathrm{nm}$.
The principal simulations use
$\mu_0H_0\in\{5,9.5,13\}~\mathrm{mT}$, where
$H_0=|\mathbf{H}_0|$. These field values allow us to examine how
the magnetic response changes as the spin-wave dispersion shifts
relative to the fixed acoustic spectrum.

We numerically solve the Landau--Lifshitz--Gilbert (LLG) equation
using MuMax3~\cite{Vansteenkiste2014} within the Aithericon
framework~\cite{Aithericon2026}. The LLG equation describes how
the magnetization responds to the effective magnetic field,
including precession and damping. For the normalized magnetization
$\mathbf{m}=\mathbf{M}/M_s$, it
reads~\cite{LandauLifshitz1935,Gilbert2004}
\begin{equation}
\frac{\partial\mathbf{m}}{\partial t}
=
-\gamma\mu_0\,\mathbf{m}\times\mathbf{H}_{\mathrm{eff}}
+\alpha\,\mathbf{m}\times
\frac{\partial\mathbf{m}}{\partial t},
\label{eq:llg}
\end{equation}
where $\gamma=2\pi\times28~\mathrm{GHz\,T^{-1}}$ is the magnitude
of the gyromagnetic ratio, $M_s$ is the saturation magnetization,
and $\alpha$ is the Gilbert damping parameter. The total effective
field is
\begin{equation}
\mathbf{H}_{\mathrm{eff}}
=
\mathbf{H}_0
+\mathbf{H}_{\mathrm{demag}}
+\mathbf{H}_{\mathrm{ex}}
+\mathbf{H}_{\mathrm{me}}.
\label{eq:effective_field}
\end{equation}
The terms denote the external, demagnetizing, exchange, and
magnetoelastic fields, respectively. The magnetoelastic contribution
provides the coupling between the prescribed traveling strain
and the magnetization dynamics.

We use $M_s=1.288\times10^6~\mathrm{A\,m^{-1}}$,
$A_{\mathrm{ex}}=15~\mathrm{pJ\,m^{-1}}$, and $\alpha=0.0043$,
obtained from experimental measurements of CoFeB thin
films~\cite{Conca2014}. These parameters describe a representative
film rather than a fit to a specific sample; CoFeB properties depend
on composition, thickness, interfaces, and
annealing~\cite{Gowtham2016,Iihama2014}.
This distinction is relevant when interpreting the quantitative
resonance conditions and propagation lengths, which depend on
the magnetic parameters.

For these parameters, the exchange length is
$\ell_{\mathrm{ex}}=
\sqrt{2A_{\mathrm{ex}}/(\mu_0M_s^2)}
\simeq3.8~\mathrm{nm}$.
The cell size along $x$ ($3.91~\mathrm{nm}$) is comparable to
$\ell_{\mathrm{ex}}$, while the $y$ and $z$ cell sizes are smaller.

The prescribed time-dependent shear strain $\epsilon_{xz}$ drives the
magnetization through its magnetoelastic effective field.
We retain only this strain component to isolate the corresponding
shear coupling and set all other strain components to zero. We chose this strain component as a Rayleigh SAW has non-vanishing $\epsilon_{xz}$ and $\epsilon_{xx}$ components and $\epsilon_{xx}$ does not couple to the dynamic magnetization in the linear regime \cite{Kuss2021}.
Additionally, we neglect the backaction of spin dynamics on
the SAW, such that $\epsilon_{xz}$ is independent of the
dynamic magnetization components.
With the tensor shear strain convention, the retained
magnetoelastic energy density is
\begin{equation}
u_{\mathrm{me}}
=
2B_2\epsilon_{xz}m_xm_z,
\label{eq:magnetoelastic_energy}
\end{equation}
which gives
\begin{equation}
\mathbf{H}_{\mathrm{me}}
=
-\frac{1}{\mu_0M_s}
\frac{\partial u_{\mathrm{me}}}{\partial\mathbf{m}}
=
-\frac{2B_2\epsilon_{xz}}{\mu_0M_s}
\left(
m_z\hat{\mathbf{x}}+m_x\hat{\mathbf{z}}
\right).
\label{eq:magnetoelastic_field}
\end{equation}
We assume $B_2=-8.8\times10^6~\mathrm{J\,m^{-3}}$, following Ref.~\cite{Geilen2025}.
In our geometry, $m_x\approx 1$ and $m_z\approx 0$, resulting in a single-component approximation that isolates the response
associated with the selected shear coupling, while excluding
other strain-mediated contributions to the magnetic dynamics.

\subsection{Prescribed strain and excitation protocols}

\begin{figure}[tb]
\centering
\includegraphics[width=\linewidth]
{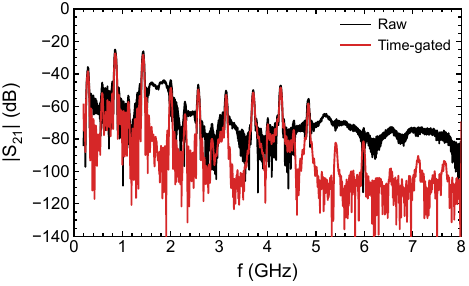}
\caption{ Experimental characterization of the split-finger IDT
device (Al/Ti electrodes on LiNbO$_3$). Measured transmission $S_{21}$ in decibels as a function
of frequency before gating (black, Raw) and after gating
(red, Gated).}
\label{fig:IDT_measurement}
\end{figure}

Having specified the magnetic system, we now define the traveling
excitation that drives it. Following the Fourier-synthesis approach
of Refs.~\cite{Schulein2015,Weiss2018}, we superimpose ten harmonics
of a fundamental IDT frequency $f_1=354.167~\mathrm{MHz}$ to
form a periodic sequence of localized strain pulses propagating
along the film. The pulses travel at the velocity
$\vsaw=3.4~\mathrm{km\,s^{-1}}$, characteristic of a Rayleigh-type
SAW on a LiNbO$_3$ substrate, which gives a fundamental wavelength
$\lambda_1=\vsaw/f_1\simeq9.60~\mu\mathrm{m}$. Such a multiharmonic excitation
can be experimentally implemented by split-finger IDT designs, which enable the generation of a
fundamental SAW and selected higher harmonics using a single transducer~\cite{Schulein2015}.
To demonstrate this, we experimentally realized multiharmonic SAW generation by fabricating sets of split-finger IDTs
with six fingers per period with a finger width of $1~\mu\mathrm{m}$, on
a $500~\mu\mathrm{m}$-thick piezoelectric Y-cut LiNbO$_3$ substrate, launching SAWs
that propagate along the $Z$ direction. The IDTs consist of Al($70~\mathrm{nm}$)/Ti($10~\mathrm{nm}$) electrodes,
patterned by electron-beam lithography (EBL) and deposited by electron-beam evaporation.
The transmitting and receiving IDTs are separated by $1.2~\mathrm{mm}$. To study the SAW,
we connect the opposing IDTs to a vector network analyzer.
By measuring the transmission parameter $S_{21}$ and applying time gating,
we extract the transmitted SAW amplitude and investigate the transmission
of the Rayleigh-type SAW mode in the gigahertz range. Figure~\ref{fig:IDT_measurement}
presents the measured raw and time-gated transmission spectra, revealing multiple harmonics
extending into the gigahertz range. This multiharmonic response provides experimental support
for accessing several excitation frequencies with a single transducer, forming the basis for
constructing traveling strain waveforms from discrete acoustic Fourier components.
Simulations that vary the harmonic count
are reported in the Supplemental Material.

Each harmonic has phase
$k_nx-\omega_n(t-t_0)$~\cite{Rovillain2022}, where
$k_n=nk_1$, $\omega_n=n\omega_1$,
$k_1=2\pi/\lambda_1$, and $\omega_1=2\pi f_1$.
The imposed strain is
\begin{equation}
\epsilon_{xz}(x,t)
=
W(x)A_{\epsilon_{xz}}
\sum_{n=1}^{10}
\cos\!\left[k_nx-\omega_n(t-t_0)\right].
\label{eq:strain_drive}
\end{equation}

For the ten-harmonic drive, each harmonic has the dimensionless strain
amplitude $A_{\epsilon_{xz}}=10^{-3}$, so that the multiharmonic strain pulse
reaches a peak value of about $10^{-2}$.
The excitation frequencies are given by $f_n=nf_1$, with $n=1,\ldots,10$,
where $f_1\simeq0.354~\mathrm{GHz}$.
The relative phases and frequencies determine the interference
pattern of the harmonics, producing a traveling waveform whose
temporal and spatial structure differs from that of a single
sinusoidal drive. The stationary Tukey (tapered-cosine) window
$W(x)$ confines the source within the unit cell while the harmonic
interference pattern propagates through it along $+x$.
In addition to this window, the Gilbert damping is increased towards
the edges of the unit cell. Since the simulations use periodic boundary
conditions along $x$, this absorbing region prevents spin waves from
leaving through one edge and re-entering through the opposite one,
i.e., it suppresses excitations spilling over from neighboring cells. Without windowing, each harmonic satisfies
$\omega_n/k_n=\vsaw$. The finite spatial window broadens its
wave-vector spectrum around $k_n$, as in finite-window Fourier
analysis~\cite{Harris1978}. Thus, the $k_n$ denote central wave
vectors, and the drive consists of recurring features with a finite bandwidth.
Accordingly, the synthesized source can be understood as intermediate
between the two limits introduced in Sec.~\ref{sec:phase-matching}:
each pulse is localized to about $\lambda_1/10$, so its spectral envelope extends to $\sim k_{10}$,
but the periodicity of the pulse train concentrates the spectrum in discrete bands $(k_n,f_n)$,
broadened by the finite window. A phase velocity-matched mode is excited efficiently when it coincides with one of these bands;
between bands it is reached only by their spectral tails and responds weakly and off resonance.

To distinguish the response to the multiharmonic waveform from that to an
individual harmonic, we compare it with a continuous single-harmonic control
retaining only the $n=10$ term of Eq.~(\ref{eq:strain_drive}), i.e.\
$f_{10}=10f_1$. Both drives use the same spatial window and, to leading order,
the same space- and time-averaged elastic energy density. For $N$ harmonics of
equal amplitude $A_N$, the cross terms between different harmonics average to
zero, so this energy scales as $NA_N^2/2$~\cite{Auld1990,Kinsler2000}, whereas
the peak strain, reached when all harmonics are in phase, scales as $NA_N$.
Matching the energy of the ten-harmonic drive with a single harmonic
($N=1$) requires $A_{\mathrm{ctrl}}=\sqrt{10}\,A_{\epsilon_{xz}}\simeq3.2\times10^{-3}$,
and its peak strain is then about three times smaller than that of the
multiharmonic pulse ($\simeq10^{-2}$). In the harmonic-count study
(Supplemental Material), by contrast, every included harmonic keeps the
amplitude $A_{\epsilon_{xz}}=10^{-3}$, so the total drive strength grows with
the number of harmonics. Because the drive energy of the control is equal,
differences between the two responses reflect the spectral distribution and
source profile rather than the total drive strength; note that the resonant
tenth-harmonic component is larger in the control, so the wake appears despite
a weaker resonant component. At the reference amplitude, $|m_x|,|m_z|\lesssim10^{-2}$
(Fig.~\ref{fig:fig4_panel}), so the response is predominantly linear; the
departures from linear scaling that appear at larger drive amplitudes are
analyzed in Sec.~\ref{sec:nonlinear}.

We analyze the resulting magnetization dynamics in reciprocal
and real space to identify the excited modes and their spatial
evolution. Specifically, we analyze $m_z(x,t)$ using its
two-dimensional space--time fast Fourier transform (FFT),
denoted by $\widetilde{m}_z(k,f)$.
Panels (a)--(c) of Fig.~\ref{fig:fig4_panel} show
$|\widetilde{m}_z|/\max(|\widetilde{m}_z|)$ for the multiharmonic drive,
with each panel normalized to its own maximum. Their colors therefore
compare spectral structure within a panel, not absolute amplitudes
between fields. The reference spin-wave dispersions, obtained from
weak broadband sinc excitation, are shown in Fig.~S1 of the
Supplemental Material. The real-space profiles in panels (d)--(i) of
Fig.~\ref{fig:fig4_panel} retain common absolute scales for $m_z$ and,
separately, for $\epsilon_{xz}$, with $x=0$ at the center of the unit
cell. Together, these representations allow us to distinguish
changes in spectral selection from changes in the spatial structure of
the driven magnetization.

\section{Results and Discussion}
\subsection{Field-selective excitation and wake characterization}

We first examine how the applied magnetic field determines which
spin-wave modes are excited by the prescribed SAW strain.
The reference spin-wave dispersions $f_{\mathrm{SW}}(k,H_0)$ at
$\mu_0H_0=5$, $9.5$, and $13~\mathrm{mT}$ are presented in
Fig.~S1 of the Supplemental Material~\cite{SupplementalMaterial}.
The nominal acoustic harmonic coordinates $(k_n,f_n)$ remain
fixed during the field sweep, whereas the spin-wave branch shifts
upward in frequency. The magnetic field therefore changes the
spectral overlap between the acoustic drive and the spin-wave
modes. Near the nominal acoustic wave vectors, the spin-wave
branch lies between neighboring harmonics (the $7^{\text{th}}$ and
$8^{\text{th}}$) at $5~\mathrm{mT}$, approaches the tenth harmonic
at $9.5~\mathrm{mT}$, and moves above the available harmonic range
at $13~\mathrm{mT}$.

\begin{figure}[!htbp]
\centering
\includegraphics[width=0.99\columnwidth]{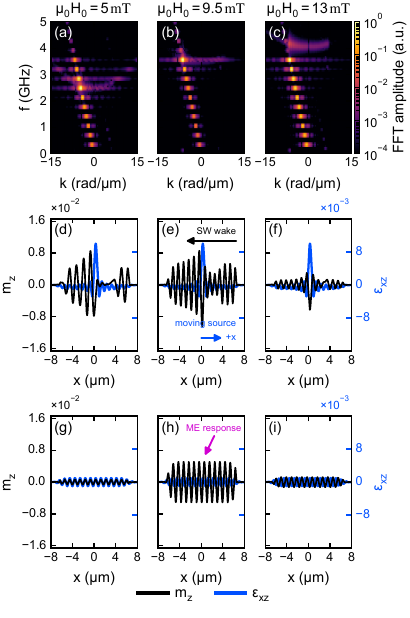}
\caption{ Field-selective magnetic response to multiharmonic and
single-harmonic SAW excitation at $\mu_0H_0=5$, $9.5$, and
$13~\mathrm{mT}$ (columns). (a)--(c)~FFT magnitude under
simultaneous excitation by all ten harmonics, normalized
independently in each panel as $|\tilde m_z|/\max|\tilde m_z|$.
(d)--(f)~Multiharmonic magnetization (black, $m_z$) and strain
(blue, $\epsilon_{xz}$) profiles; the magnetic wake trails the
strain pulse (moving along $+x$) and is most pronounced at
$9.5~\mathrm{mT}$. (g)--(i)~Corresponding profiles under continuous
single-harmonic SAW excitation at the tenth harmonic, normalized
to the same total acoustic energy as the multiharmonic drive
(single-harmonic amplitude $\sqrt{10}$ times the per-harmonic
amplitude in (d)--(f)), showing a spatially periodic magnetic
response. All profiles in (d)--(i) are snapshots at
$t=2.2~\mathrm{ns}$ with $x=0$ at the center of the unit cell and
use common scales for $m_z$ and, separately, for
$\epsilon_{xz}$.  }
\label{fig:fig4_panel}
\end{figure}

Figure~\ref{fig:fig4_panel}(a)--(c) shows the response to
simultaneous excitation by all ten harmonics, obtained from MuMax3
simulations. The horizontal bands appear at the drive frequencies
$f_n$, and those that overlap with the spin-wave branch (Fig.~S1)
indicate the harmonics that can excite spin waves. Because each
FFT panel is normalized independently, we use the real-space
profiles to compare amplitudes across fields.

To determine how this field-dependent spectral selection manifests
in real space, we compare the $m_z(x)$ and $\epsilon_{xz}(x)$
profiles in Fig.~\ref{fig:fig4_panel}(d)--(f) at
$t=2.2~\mathrm{ns}$. The prescribed strain is independent of the
bias field, whereas the magnetic amplitude and spatial structure
change substantially. At $9.5~\mathrm{mT}$, the magnetization
(black) shows oscillations trailing the strain pulse, i.e., to the
left of the strain maximum (blue), which form a pronounced magnetic
wake associated with the dominant response near the tenth harmonic
[Fig.~\ref{fig:fig4_panel}(e)]. The oscillations to the right of
the strain maximum are not a response to that pulse. They are the
trailing end of the wake of the previous SAW pulse in the periodic sequence: the pulses
are spaced by $\lambda_1=9.6~\mu\mathrm{m}$, which is comparable to
$L_{\mathrm{decay}}\approx7.9~\mu\mathrm{m}$ (see below), so this
wake has not fully decayed when the next pulse arrives.  

The contrasting responses demonstrate the importance of source
localization. Unlike continuous single-harmonic SAW excitation,
which produces a spatially periodic forced response,
multiharmonic SAW excitation provides a broad wave-vector spectrum
from which phase matching selects the excited spin-wave mode.
The resulting magnetic excitation extends behind the localized
strain pulse, forming the wake observed in
Fig.~\ref{fig:fig4_panel}(d)--(f).

The tenth-harmonic response in Fig.~\ref{fig:fig4_panel}(g)--(i)
provides a complementary view of the excitation mechanism. Under
continuous single-harmonic SAW excitation, the response is
spatially periodic and lacks the pronounced wake profile observed
under multiharmonic SAW excitation. At $9.5~\mathrm{mT}$, its
enhancement near
$\omega_{10}\simeq\omega_{\mathrm{SW}}(k_{10},H_0)$ is consistent
with resonant magnetoelastic excitation~\cite{Dreher2012,Geilen2022,Kunz2026}.
The response is weaker at $5$ and $13~\mathrm{mT}$; its amplitude
and phase depend on detuning, coupling, damping, and transient
evolution~\cite{Dreher2012,Weiler2011}. The single-harmonic control
therefore establishes the field-selective resonance response,
while the multiharmonic comparison reveals the additional influence
of the spatiotemporal structure of the excitation.

The phase relation between $m_z$ and $\epsilon_{xz}$ further
distinguishes the two excitation schemes. Under continuous
single-harmonic SAW excitation, $m_z$ and $\epsilon_{xz}$
oscillate at the same frequency, so their phase shift is constant
in space [Fig.~\ref{fig:fig4_panel}(g)--(i)]. This shift changes
systematically with the field: the two curves are nearly in phase
at $5~\mathrm{mT}$, close to quadrature at $9.5~\mathrm{mT}$, and
in antiphase at $13~\mathrm{mT}$. This progression from
$\approx0$ through $\approx\pi/2$ to $\approx\pi$ is characteristic
of a driven resonance, in which the phase of the response relative
to the drive passes through $\pi/2$ as the spin-wave branch is
tuned through $\omega_{10}$ \cite{Kunz2024,Kunz2026}.

Under multiharmonic SAW excitation, the strain is a broadband sum
of ten harmonics, whereas the magnetization is dominated by the
near-resonant component and its trailing wake. The two signals
therefore contain different frequency components with different
wave vectors, and their relative phase varies with position
[Fig.~\ref{fig:fig4_panel}(e)]. At $9.5~\mathrm{mT}$, at the center
of the strain pulse ($x\approx0.3~\mu\mathrm{m}$),
$\epsilon_{xz}$ is positive while $m_z$ is negative. Moving behind
the pulse, the relative phase drifts, and at a distance of about
$5~\mu\mathrm{m}$ to the left of the pulse center, both oscillate
in phase. This position-dependent phase reflects the broad
spectral content of the localized pulse and is absent in the
single-frequency resonant response. Because $\omega_{10}/k_{10}=\vsaw$, resonance at the tenth harmonic
requires
$\omega_{\mathrm{SW}}(k_{10},H_0)/k_{10}\simeq\vsaw$.
Magnetoelastic resonance and approximate Cherenkov phase-velocity
matching therefore coincide for this harmonic, so the
single-harmonic control cannot distinguish their respective
contributions. The pronounced wake under multiharmonic SAW
excitation, absent in the corresponding single-harmonic response,
provides additional evidence for a Cherenkov-type excitation
mechanism. The effect of progressively adding harmonics on the
magnetization dynamics is shown in the Supplemental Material
(Fig.~S6).

In contrast to the fast exchange waves emitted by picosecond
strain pulses~\cite{Filatov2026}, the phase-matched mode here is
dipolar. The wake decays spatially with a $1/e$ amplitude decay
length of $L_{\mathrm{decay}}\approx7.9~\mu\mathrm{m}$ at an
applied external field of $9.5~\mathrm{mT}$ (see Supplemental Material
~\cite{SupplementalMaterial}). The accompanying animation
illustrates the propagation of the strain profile and the
resulting magnetization dynamics at different applied magnetic
fields (see the Data Availability section).

\subsection{Drive-amplitude dependence and nonlinear harmonic generation}
\label{sec:nonlinear}

\begin{figure}[t]
    \centering
    \includegraphics[width=\columnwidth]{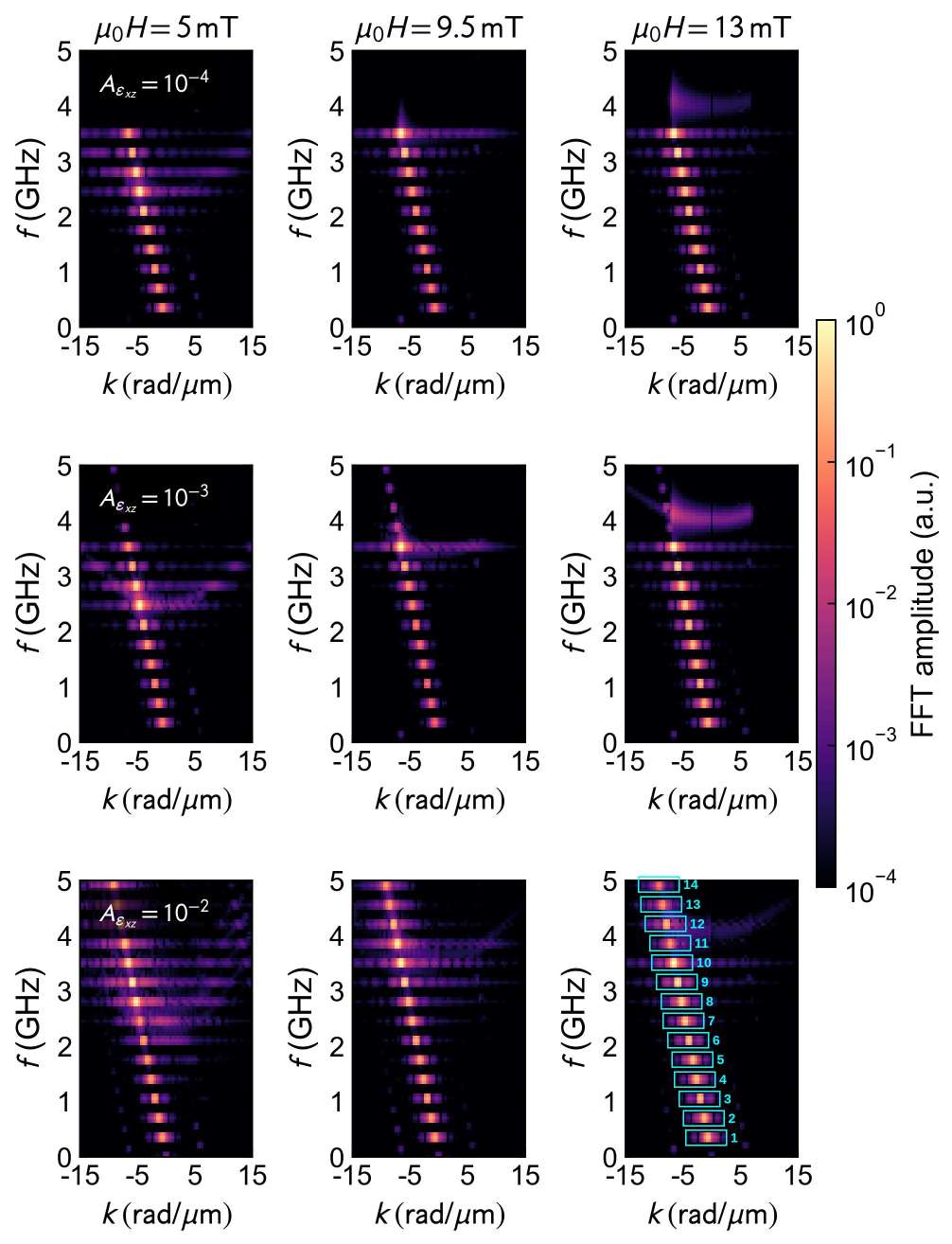}
    \caption{Drive-amplitude dependence of the spin-wave response (FFT
    amplitude of $m_z$ in the $(k,f)$ plane) at $\mu_0H_0=5$, $9.5$, and
    $13~\mathrm{mT}$ (columns) and $A_{\epsilon_{xz}}=10^{-4}$, $10^{-3}$, and
    $10^{-2}$ (rows). Cyan boxes in the $13~\mathrm{mT}$ column mark the
    harmonics $n=1$--$14$ on the line $f=\vsaw k/2\pi$ (guides to the eye);
    $n\le10$ are driven, $n=11$--$14$ are not.}
    \label{fig:amplitude}
\end{figure}

To test whether the response remains linear, we repeat the simulations for
$A_{\epsilon_{xz}}=10^{-4}$, $10^{-3}$, and $10^{-2}$ at $\mu_0H_0=5$, $9.5$,
and $13~\mathrm{mT}$ (Fig.~\ref{fig:amplitude}). With increasing amplitude,
additional broad spectral features emerge at higher frequencies while the
dominant spin-wave branch remains visible. Linear dynamics about a fixed
equilibrium contain only the spectral components of the drive, so this new
spectral weight indicates nonlinear magnon--magnon
interaction~\cite{Geilen2025}.

\begin{figure}[t]
    \centering
    \includegraphics{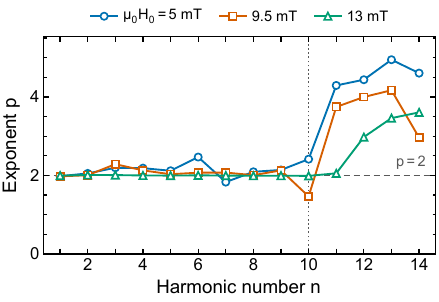}
    \caption{Global exponent $p$ in $P_n\propto A^p$ versus harmonic number
    $n$ for $\mu_0H_0=5$, $9.5$, and $13~\mathrm{mT}$, fitted over all three
    amplitudes. The dashed line marks linear response ($p=2$); the dotted
    line marks the highest driven harmonic, $n=10$. At $13~\mathrm{mT}$ the
    value at $n=11$ averages a superquadratic and a saturating regime (see
    text).}
    \label{fig:exponents}
\end{figure}

To quantify this, we integrate $|\tilde m_z(k,f)|^2$ around the first fourteen
harmonics, $f_n=nf_1$ and $|k_n|=n|k_1|$ with
$|k_1|=2\pi f_1/\vsaw=0.655~\mathrm{rad}\,\mu\mathrm{m}^{-1}$, to obtain the
power $P_n$ (integration windows and the full power curves in Sec.~SVII and
Fig.~S8 of the Supplemental Material). The driven orders $n=1$--$10$ serve as
a control, for which a linear response gives $P_n\propto A^2$; the undriven
orders $n=11$--$14$ probe nonlinear generation. We characterize the scaling by
the exponent $p$ in $P_n\propto A^p$, so that $p=2$ corresponds to linear
response, and fit it either over all three amplitudes (global $p$) or between
adjacent amplitudes (local $p$). Figure~\ref{fig:exponents} shows the global
exponent versus $n$.

For the driven harmonics, the response is close to linear. At
$13~\mathrm{mT}$ all driven harmonics have $p=1.99$--$2.01$, and at $5$ and
$9.5~\mathrm{mT}$ most of them also stay near $p=2$. The exception is $n=10$ at
$9.5~\mathrm{mT}$, which is strongly enhanced and saturates between $10^{-3}$
and $10^{-2}$ (global $p=1.47$), presumably because of its proximity to the
spin-wave branch. The clearest signature of nonlinear generation is the first
undriven harmonic, $n=11$. At $5$ and $9.5~\mathrm{mT}$ its exponent jumps to
$p\approx3.7$--$5$, and at $9.5~\mathrm{mT}$ and $A_{\epsilon_{xz}}=10^{-2}$
its power even exceeds that of the saturated driven harmonic $n=10$. At
$13~\mathrm{mT}$, where the spin-wave branch lies above the driven harmonics,
$n=11$ grows superquadratically (local $p\approx3$) only up to $10^{-3}$ and
nearly saturates (local $p\approx1$) beyond, so its global $p=2.05$ averages
two regimes rather than indicating a linear response. The global exponent
reaches $p\gtrsim3$ only from $n=12$ on ($p=3.0$, $3.5$, and $3.6$ for
$n=12$--$14$). The onset of nonlinear harmonic generation thus shifts to
higher orders as the field increases, and generation is most pronounced at
low fields (Fig.~S8 of the Supplemental Material~\cite{SupplementalMaterial}).

\subsection{Experimental implications and limitations}

The spin-Cherenkov condition identified above can, in principle, be
tested with established experimental techniques. The spin-wave
wavelength of about $1~\mu\mathrm{m}$ found in
Fig.~\ref{fig:fig4_panel} can be resolved by microfocused
Brillouin light scattering (BLS)~\cite{Sebastian2015,Madami2012,Sandercock1982,Demokritov2001}.
The shorter-wavelength solution~II could instead be probed
electrically through acoustic spin pumping and the inverse spin Hall
effect~\cite{Weiler2012,Braecher2017}. Its excitation requires broader
acoustic frequency and wave-vector coverage and sufficient
magnetoelastic coupling~\cite{Seeger2023}. Together, these
complementary optical and electrical detection approaches provide
routes to experimentally testing the predicted spin-Cherenkov
excitation across different wavelength regimes.

An experimental implementation also requires a traveling strain
waveform with sufficient harmonic content and a controlled phase
relationship between its components. The driving waveform could be
generated either by phase-coherent Fourier synthesis or by exciting a
broadband IDT~\cite{Schulein2015,Fall2017,Fall2018}. Furthermore, we
have experimentally generated and detected SAWs using a
floating-electrode broadband IDT capable of exciting multiple SAW
harmonics in the GHz regime. These results provide an experimental
basis for developing the localized, delta-pulse-like strain waveform
required to realize the proposed excitation scheme.

The present model has several limitations. It isolates the magnetic
response to a prescribed shear-strain component, $\epsilon_{xz}$,
neglecting acoustic backaction. The strain field is imposed rather
than solved self-consistently. Furthermore, the model omits magnetic
anisotropies other than shape anisotropy, including the uniaxial anisotropy relevant to CoFeB on
LiNbO$_3$~\cite{Seeger2023}, as well as interfacial contributions to
thin-film spin-wave dynamics~\cite{Szulc2024,Okada2017}. It also does
not account for variations in the alloy composition of CoFeB, which
can influence its saturation magnetization, magnetic anisotropy, and
damping, or for microstructural variations arising from differences in
film deposition and processing~\cite{Gayen2017CoFeB}. These effects can
modify the spin-wave dispersion, shift the spin-Cherenkov excitation
conditions, and alter spin-wave propagation and attenuation.
Additional analyses of magnetic-field orientation, harmonic
content, film thickness, and attenuation are provided in the
Supplemental Material~\cite{SupplementalMaterial}, which includes
Refs.~\cite{Heinz2020,Perera2017,Wang2021,JCGM2008,KalinikosSlavin1986,Yan2013,Dreher2012,Fandan2020,Wang2021,OrdonezRomero2009},
together with estimates of linewidth, lifetime, group velocity, and
propagation length. These analyses provide further context for
assessing the robustness of the predicted response and identifying
the material and excitation parameters most relevant to experimental
realization. 

\section{Conclusion}

We have shown by micromagnetic simulations that a localized, Fourier-synthesized
SAW strain pulse excites finite-wave-vector, dipole-dominated spin waves in a
10-nm-thick CoFeB film through velocity-based phase matching. Tuning the
bias field shifts the spin-wave branch relative to the fixed acoustic harmonics:
the response is nonresonant at $5~\mathrm{mT}$, strongest at $9.5~\mathrm{mT}$,
where the branch approaches the tenth harmonic, and weak at $13~\mathrm{mT}$,
where the branch lies above the driven harmonics. At $9.5~\mathrm{mT}$ the
multiharmonic drive leaves a magnetization wake behind the strain pulse with a
 decay length of about $8~\mu\mathrm{m}$, whereas a continuous
single-harmonic drive of equal acoustic energy gives only a spatially periodic
response. Because magnetoelastic resonance and phase-velocity matching coincide
at the tenth harmonic, the wake provides evidence for a Cherenkov-type
mechanism rather than a proof that separates the two. At larger drive
amplitudes, power appears at undriven harmonics with exponents of
$p\approx3.7$--$5$ at $5$ and $9.5~\mathrm{mT}$, indicating nonlinear
harmonic generation that is stronger at lower fields, while driven harmonics
remain close to quadratic scaling. Together with the measured multiharmonic
transmission of split-finger IDTs, these results identify the harmonic content,
phase coherence, and drive amplitude of the strain waveform as the key
parameters for an experimental realization, for example by microfocused
Brillouin light scattering.

\section{Acknowledgments}
We acknowledge financial support from the European Research Council (ERC)
under the European Union's Horizon Europe research and innovation programme
(Grant Agreement No.~101044526, MAWiCS).

\section{Use of Artificial intelligence}

Claude (Anthropic; \textit{Claude Sonnet 5.5}) was used to assist with
language editing, manuscript formatting, refinement of scientific
explanations, and checks of algebraic and numerical consistency. The authors
directed the revisions, independently verified the AI-assisted text and
checks, and retain responsibility for the scientific content, numerical
results, references, and conclusions.

\section{Data availability}
The simulation data and MuMax3 input files supporting the findings of
this study are openly available \cite{noman_zenodo_2026}.


\nocite{Fandan2020,Gerevenkov2025Regimes,KalinikosSlavin1986,Habil,Klingler2016}

\bibliography{Bibliography}

\end{document}